\documentclass[11pt,a4paper]{article}

\newif\ifdraft
  \draftfalse

\usepackage[margin=1in]{geometry}
\usepackage{microtype}
\usepackage{lmodern}
\usepackage{stmaryrd}
\usepackage{amsmath,amsfonts,amssymb,amsthm}
\usepackage{thmtools,thm-restate}
\makeatletter
\@ifundefined{newcounteralias}{}{%
  \renewcommand\thmt@autorefsetup{%
    \@xa\def\csname\thmt@envname autorefname\@xa\endcsname\@xa{\thmt@thmname}%
  }%
}
\makeatother
\usepackage{mathtools}
\usepackage{nicefrac}

\usepackage{graphicx}
\usepackage{xcolor}
\usepackage{booktabs}
\usepackage{tabularx}
\usepackage{enumitem}

\usepackage{tikz}
\usetikzlibrary{calc}
\usepackage{pgfplots}
\pgfplotsset{compat=newest}
\usepackage{pgfplotstable}

\pgfplotsset{
  discard if not/.style 2 args={
    x filter/.code={
      \edef\tempa{\thisrow{#1}}
      \edef\tempb{#2}
      \ifx\tempa\tempb\else
        
      \fi
    }
  }
}
\pgfmathdeclarefunction{lg2}{1}{\pgfmathparse{ln(#1)/ln(2)}}
\pgfmathdeclarefunction{lg10}{1}{\pgfmathparse{ln(#1)/ln(10)}}

\usepackage[noend]{algorithmic}
\usepackage[boxed]{algorithm}
\makeatletter
\g@addto@macro\fst@algorithm{\def\@fs@mid{\kern6pt}}
\makeatother

\newcommand{\algcomment}[1]{\colorbox{black!10}{#1}}

\newcommand{\LineIfElse}[3]{ \STATE \algorithmicif\ {#1}\ \algorithmicthen\ {#2} \algorithmicelse\ {#3} }

\usepackage[square,numbers]{natbib}
\usepackage[pagebackref,colorlinks=true,
  linkcolor=red!40!black,
  citecolor=green!40!black,
  urlcolor=blue!40!black,
  filecolor=magenta!40!black,
  pdfdisplaydoctitle=true
]{hyperref}
\newcommand*{\doi}[1]{%
  \begingroup
    \urlstyle{rm}%
    doi:~\href{https://doi.org/#1}{\nolinkurl{#1}}%
  \endgroup
}
\usepackage[nameinlink,sort&compress,capitalize]{cleveref}

\providecommand*{\backref}[1]{}
\renewcommand*{\backref}[1]{}
\providecommand*{\backrefalt}[4]{}
\renewcommand*{\backrefalt}[4]{%
  \ifcase #1%
  \or [p.~#2.]%
  \else [pp.~#2.]%
  \fi%
}

\ifdraft
  \usepackage{showlabels}
  \usepackage[backgroundcolor=gray!10,textsize=footnotesize]{todonotes}
\else
  \newcommand{\todo}[2][]{}
\fi

\newtheorem{theorem}{Theorem}[section]
\newtheorem{lemma}[theorem]{Lemma}

\newtheorem{claim}[theorem]{Claim}
\crefname{claim}{Claim}{Claims}

\theoremstyle{definition}

\crefname{rrule}{Rule}{Rules}

\newcommand{\prob}[1]{\textnormal{\textsc{#1}}}

\DeclareMathOperator{\rank}{rank}
\DeclareMathOperator{\dist}{dist}

\newcommand{\ie}{i.\,e.,\ }

\DeclareMathOperator{\scov}{sc}
\DeclareMathOperator{\minhc}{minhc}
\DeclareMathOperator{\perfm}{pm}

\newcommand{\calC}{\mathcal{C}}
\newcommand{\calF}{\mathcal{F}}
\newcommand{\calL}{\mathcal{L}}
\newcommand{\cS}{\mathcal S}
\usepackage{xurl}

\newcommand{\FF}{\mathbb{F}}

\hypersetup{pdftitle={Subexponential-Time Algorithms for k-Set Cover and Hamiltonicity via Containers},pdfauthor={Tomohiro Koana and Soh Kumabe and Jesper Nederlof}}

\title{Subexponential-Time Algorithms for $k$-Set Cover and Hamiltonicity via Containers}
\author{Tomohiro Koana\footnote{Graduate School of Information Science and Technology, The University of Tokyo, Japan.} \and Soh Kumabe\footnote{CyberAgent, Inc., Tokyo, Japan.} \and Jesper Nederlof\footnote{Utrecht University, Utrecht, The Netherlands.}}
\date{\vspace{-3em}}
\begin{document}
\maketitle

\begin{abstract}
We give subexponential-time algorithms for \prob{$k$-Set Cover}
and \prob{Hamiltonicity}. Given a family of
sets of size at most $k$ on an $n$-element universe, we compute the minimum
size of a set cover in $2^{O\left(kn(\log\log n)/\sqrt{\log n}\right)}$ time. This refutes the Set Cover Conjecture of Cygan et al.~[ACM Trans. Algorithms 12(3), 2016]. More generally, the
algorithm runs in subexponential time whenever $k=o(\sqrt{\log n})$.
For directed graphs on $n$ vertices, we determine whether it has a Hamiltonian cycle in
$2^{O\left(n(\log\log n)^2/\sqrt{\log n}\right)}$ time. 

Both algorithms rely on a new sparsification lemma that builds on the container method from extremal combinatorics to reduce the input to sparse instances. Given this sparsification and relatively standard reductions, the results follow from the recent algorithms refuting the Exponential Time Hypothesis by Anthropic and OpenAI.
\end{abstract}

\section{Introduction}\label{sec:introduction}

Many exact algorithms for covering and connectivity problems use dynamic programming over subsets of an $n$-element ground set. In \prob{$k$-Set Cover} the goal is to cover $[n]$ with as few sets as possible from a given family of subsets of $[n]$, each of size at most $k$. The dynamic program considers the sets in the family one by one and indexes its table by the set of elements covered so far. In \prob{(undirected) Hamiltonicity} the goal is to determine whether an (undirected) graph contains a Hamiltonian cycle. The algorithms of Bellman~\citep{Bellman1962} and Held and Karp~\citep{HeldKarp1962} index their tables by the set of vertices on a partial path and by its endpoint. The two dynamic programs run in $2^n$ times a polynomial in the input size and use exponential space. Inclusion--exclusion reduces the space requirement to polynomial space without significant increase in running time~\citep{Karp1982}.

Improving the base~$2$ of these running times has been a long-standing goal.
For \prob{undirected Hamiltonicity}, Bj\"orklund~\citep{Bjorklund2014} gave a
randomized $O(1.657^n)$-time algorithm, and for \prob{Hamiltonicity} a
randomized $O(1.9133^n)$-time algorithm was found only
recently~\citep{KoanaKumabe2026}. For \prob{Set Cover}, Cygan et
al.~\citep{CyganEtAl2016} formulated the \emph{Set Cover Conjecture}. It states that, for
each~$\varepsilon>0$, there is a constant $k$ such that \prob{$k$-Set Cover}
cannot be solved in $(2-\varepsilon)^n$ time. It was motivated by an apparent ``symmetry'' between \prob{$k$-Set Cover} and \prob{$k$-CNF Sat}:\footnote{In the \textsc{$k$-CNF Sat} problem one is asked to determine if a given $k$-CNF formula on $n$ variables is satisfiable.}
\begin{enumerate}[label=\textup{(\arabic*)}]
    \item For a long time, the running times of the fastest algorithms for both problems were $2^{(1-\frac{1}{\Theta(k)})n}$ (\cite{Koivisto2009,PaturiPudlakZane1997,Schoening1999}, see also the discussion in~\cite[Section 3]{Nederlof2016}),
    \item \prob{$k$-CNF Sat} can be efficiently reduced to \prob{$k$-Hitting Set}\footnote{Given subsets of $[n]$ of size at most $k$, find a smallest set that intersects them all, where $[n]$ denotes $\{1,\ldots,n\}$.} (see~\cite{CyganEtAl2016}).
    Transposing the incidence matrix of the hitting set instance gives a
    \prob{Set Cover} instance whose universe consists of the original input
    sets. Each new element occurs in at most $k$ sets.
    \item\label{item:cover-hitting-parity} The parity versions of these problems are equivalent since the parity of the number of set covers of a set system equals the parity of its number of hitting sets.
\end{enumerate}

Given this symmetry, the recent subexponential-time algorithms for \prob{$k$-CNF Sat} by Anthropic~\citep{Claude2026} and OpenAI~\citep{OpenAI2026} are strong indications that \prob{$k$-Set Cover} admits similar subexponential-time algorithms.\footnote{In fact, \labelcref{item:cover-hitting-parity} and~\cite{Claude2026,OpenAI2026} imply that the parity of the number of \emph{all} set covers of a set system $\calF\subset2^{[n]}$ with sets of size at most $k=O(1)$ can be computed in $2^{o(n)}$ time  as the parity of the number of satisfying assignments to the $k$-CNF formula with clauses $\vee_{x\in F}x$ for $F\in \calF$.} But these results do not immediately
give subexponential time for either \prob{$k$-Set Cover} or \prob{Hamiltonicity}. As noted
in~\citep[p.~2]{OpenAI2026}, subexponential running times do not transfer through
reductions that enlarge the instance superlinearly, and dense instances
have this effect. A Hamiltonian cycle consists of $n$ edges, each chosen
among up to $n-1$ candidates, so writing it down takes about $n\log n$
bits. Likewise, a family of sets of size at most $k$ can have
$\Theta(n^k)$ members, and naming the members of a cover can again take
$\Theta(n\log n)$ bits. An algorithm that is subexponential in the number
of these bits need not improve on $2^n$. We show that both problems
nevertheless admit subexponential algorithms.

\paragraph{Results.}
In $k$-\prob{Set Cover}, a set system $\calF \subseteq 2^{[n]}$ of sets of size at most $k$ is given, and we need to determine the minimum size of a subfamily $\calC \subseteq \calF$ with $\bigcup_{F \in \calC}F=[n]$.
\begin{restatable}{theorem}{setcoverthm}\label{thm:set-cover}
There is a deterministic algorithm that, given an instance $\calF \subseteq 2^{[n]}$ of \prob{$k$-Set Cover},
outputs the minimum size of a subfamily $\calC \subseteq \calF$ satisfying $\bigcup_{F \in \calC}F=[n]$. It runs in
$2^{O(\epsilon\log(1/\epsilon)\,n)}$ time, where $\epsilon:=k/\sqrt{\log n}\leq1/3$, and uses polynomial space.
\end{restatable}

In particular, for $k=o(\sqrt{\log n})$ the running time is
$2^{O(kn\log\log n/\sqrt{\log n})}$ times a polynomial in the input size,
so the Set Cover Conjecture is false. Moreover, the running time is $2^{o(n)}$
times a polynomial in the input size whenever $k=o(\sqrt{\log n})$.
Curiously, it is not yet known whether \prob{$k$-CNF Sat} can be solved in $2^{o(n)}$ for all $k=o(\sqrt{\log n})$.\footnote{As of December 2026, a $2^{o(n)}$-time algorithm for \prob{$k$-CNF Sat} is only known for $k=o((\log n)^{1/4}/\sqrt{\log\log n})$.} So, in light of our results, \prob{$k$-Set Cover} currently looks slightly easier than \prob{$k$-CNF Sat}.

Our second result is a subexponential-time algorithm for \prob{Hamiltonicity}:

\begin{restatable}{theorem}{hamthm}\label{thm:hamiltonicity}
There is a deterministic algorithm that, given a directed graph $G=(V,E)$ with $n$
vertices, decides whether it has a Hamiltonian cycle. It runs in $2^{O(n(\log\log n)^2/\sqrt{\log n})}$ time and uses polynomial space.
\end{restatable}

\paragraph{Our approach.}
The crucial new idea behind both theorems is a simple new sparsification lemma that builds on the container method (introduced below).
Let $U$ be the ground set from which a solution is chosen, that is, the
input family $\calF$ in $k$-\textsc{Set Cover} or the edge set $E$ in
\textsc{Hamiltonicity}. Consider a downward-closed family $\cS\subseteq 2^U$
that contains at least one feasible solution (but not necessarily all feasible
solutions) whenever the instance is feasible.
For a parameter $\ell$, let $\cS_{\leq\ell}$ denote the members of $\cS$ of
size at most $\ell$. If $|\cS_{\leq\ell}|< d^\ell$, this lemma produces at most $d^\ell$ subsets of $U$ of size at most
$2\ell d$, called \emph{containers},
such that each set of $\cS$ is a subset of at least one container.

This lemma is established with a simple greedy algorithm typical in the container method literature (e.g.,~\cite{KleitmanWinston1982}). To construct a container for a set $S\in\cS$, we query
whether $e \in S$ for the element that is the least frequent and could potentially be in $S$. If there are at most $\ell d$ elements that remain to be queried, we can output these as the container directly. Otherwise, this least frequent element occurs in at most a $1/d$ fraction of sets in $\cS_{\leq \ell}$ that are candidates for being $S$. Hence, every affirmative answer to the query cuts the number of such candidates by a factor greater than $d$. By assumption, initially $|\cS_{\leq\ell}|< d^\ell$, so there are fewer than $\ell$ affirmative answers before a container is output. If we choose the queries in a deterministic fashion, the output is only a function of the set of affirmative queries, which belongs to $\cS_{\leq \ell}$.

We use different choices of $\cS$ in the proofs of Theorem~\ref{thm:set-cover} and Theorem~\ref{thm:hamiltonicity}.
For each $X$ that is the union of a subfamily of the \prob{$k$-Set Cover} input
$\mathcal F$, we choose the lexicographically first among the smallest
subfamilies with union~$X$. The family $\cS$ consists of these chosen subfamilies.
Each chosen subfamily is determined by its union, and at most $\ell$ input sets
cover at most $k\ell$ elements. Thus $|\cS_{\leq\ell}|\leq
\bigl|\binom{[n]}{\leq k\ell}\bigr|$.

For \prob{Hamiltonicity}, the members of $\cS \subseteq 2^{E}$ are systems of disjoint paths, including the optimal tour with one edge removed.
Among the systems with the same first, last, and internal vertices of these paths, we
keep those that are lexicographically first for some way of joining the paths into a cycle. To show that $|\cS_{\leq \ell}| \leq d^\ell$ for small $\ell$  we rely on the rank-based approach of Bodlaender et al.~\citep{BodlaenderCKN15,CyganKratschNederlof2018}.

The sparsification lemma reduces both problems to sparse instances.
We solve those instances by reducing them to Boolean CSP.
The subexponential-time algorithm for Boolean CSP follows from the recent
refutations of the Exponential Time Hypothesis~\cite{Claude2026,OpenAI2026}.

\paragraph{Sparsification lemmas and the container method.}
A \emph{container lemma} places each independent set of a hypergraph inside
one of a small number of almost independent vertex sets. The method
is now widely used in extremal and probabilistic combinatorics, from
counting families that avoid a prescribed configuration to proving
extremal results in random settings. The \emph{sparsification lemma} of
Impagliazzo, Paturi, and Zane (IPZ)~\citep{ImpagliazzoPaturiZane2001}
expresses a $k$-CNF formula on $n$ variables as a disjunction of at most
$2^{\varepsilon n}$ formulas on the same variables, each with
$O(f(k,\varepsilon)n)$ clauses, for fixed $k$ and $\varepsilon>0$ and some function $f$.
A crucial difference between this method and our new sparsification lemma is that the sparsification from~\citep{ImpagliazzoPaturiZane2001} reduces the number of \emph{constraints} while we instead reduce the number of \emph{decision variables} (\ie the search space $U$).

The container method and sparsification lemma are (in retrospect) remarkably similar. They have common roots in work on independent sets in graphs.
The graph-container arguments of Kleitman and
Winston~\citep{KleitmanWinston1982} and of Sapozhenko~\citep{Sapozhenko2001},
as well as the sparsification precursor of Johnson and
Szegedy~\citep{JohnsonSzegedy1999}, all use the same branching rule on
high-degree vertices.
The connection extends to independent sets of hypergraphs, or equivalently, downward-closed set families.
Taking complements of hitting sets reveals that the sparsification
lemma of Impagliazzo, Paturi, and Zane~\citep{ImpagliazzoPaturiZane2001}
and the proof of Theorem~A of Campos and Samotij~\citep{CamposSamotij2026}
use the same branching rule on a downward-closed family of independent
sets. Both forbid every petal when the independent set contains the
heart and forbid the heart otherwise, with different stopping rules
yielding sparse constraint systems and containers, respectively.\footnote{The analyses are also similar. For $k$-uniform input, Nederlof's write-up of the proof of the sparsification
lemma~\citep{Nederlof2026FineGrained} and Theorem~A of Campos and
Samotij~\citep{CamposSamotij2026} use the same co-degree threshold
$p^{-j}/(4k)$ for $j$-element petals when $p=(4\alpha k)^{-1}$.
After rescaling, both proofs use the potential
$\sum_{A\in\mathcal{F},\,|A|<k}p^{|A|}$ over the current forbidden sets.
Each branch that adds the petals increases it by at least $1/(8k)$, which bounds
the number of such branches and hence the number of leaves in
sparsification and the fingerprint size in Theorem~A.}

\paragraph{Related work.}
Notably, the container method already found applications in the area of exact algorithms for \prob{$k$-CNF Sat} and \prob{$k$-Coloring}. Zamir~\citep{Zamir2023} derives small containers from the structure
of the input clauses. A dense subfamily with controlled literal
degrees and low pair co-degrees yields containers that fix a constant
fraction of the variables in each branch. Building on Campos and
Samotij~\citep{CamposSamotij2026}, Han et al.~\citep{HanLinMaZhang2026}
extend this speedup to clauses of varying widths through a weighted
notion of clause spread.
An assumption that is similar to our crucial assumption that the family has few members of small size ($|\cS_{\leq \ell}| < d^\ell$ in Lemma~\ref{lem:sparsification}) has occurred in previous work on container lemmas in~\cite{Bucić_Chudnovsky_Codsi_2025}. Our Lemma~\ref{lem:sparsification} extends the container construction
implicit in the proof of \citet[Lemma~6]{Bucić_Chudnovsky_Codsi_2025} to arbitrary downward-closed families.

Krauthgamer and Trabelsi~\citep{KrauthgamerTrabelsi2019} showed that
a fast algorithm for
\prob{$k$-Set Cover} with $k=O(\log n)$ would also improve the base~$2$
of the running time for \prob{Hamiltonicity}. Their reduction cannot be directly used to deduce Theorem~\ref{thm:hamiltonicity} from Theorem~\ref{thm:set-cover} since it uses sets of size up to order $\log n$, whereas our
\prob{$k$-Set Cover} algorithm runs in subexponential time only for
$k=o(\sqrt{\log n})$.

\paragraph{Organization.}This paper is organized as follows. In
Section~\ref{sec:prel} we introduce notation and recall the results from prior work that we use.
Section~\ref{sec:supports} introduces the new sparsification lemma.
Section~\ref{sec:set-cover} proves the result on \prob{$k$-Set Cover} (Theorem~\ref{thm:set-cover}) by first giving a sparsification result and subsequently solving the sparse case. Section~\ref{sec:hamiltonicity} proves the result on \prob{Hamiltonicity} (Theorem~\ref{thm:hamiltonicity}) by first giving a sparsification result and subsequently solving the sparse case.
Appendix~\ref{sec:csp-proof} outlines how the subexponential-time algorithm for Constraint Satisfaction Problems (Theorem~\ref{thm:csp}) that we are using follows from~\citep[Theorem~D.1]{OpenAI2026}.
\section{Preliminaries}
\label{sec:prel}
\subsection{Notation}
We let $\triangle$ denote the symmetric difference between two sets. For an integer $k$,
$\binom{U}{<k}$ and $\binom{U}{\le k}$ denote the subsets of $U$
of size less than $k$ and at most $k$, respectively. We use
$\cS_{<k}$ and $\cS_{\le k}$ for the corresponding subfamilies of $\cS$.
A \emph{membership oracle} for $\cS$ tests whether a given set belongs
to $\cS$ in $O(1)$ time unless stated otherwise. A set family is
\emph{downward-closed} if it contains every subset of each of its members.

\begin{lemma}\label{lem:enum}
Given a membership oracle for a downward-closed set family $\cS \subseteq 2^{U}$, we can enumerate $\cS$ in $O(|\cS|\cdot |U|)$ time and $O(|U|)$ space.
\end{lemma}
\begin{proof}
Fix an order on $U$ (with $\max\emptyset=-\infty$). For every nonempty
$S\in\cS$, its \emph{parent} $S\setminus\{\max S\}$ is in $\cS$, so (if
$\cS\neq\emptyset$) the parent relation is a tree on $\cS$ rooted at
$\emptyset$, and the children of $S$ are the sets $S\cup\{u\}\in\cS$ with
$u>\max S$. A depth-first traversal of this tree outputs every member of
$\cS$ once and finds the children of each member with at most $|U|$
queries, in $O(|\cS|\cdot|U|)$ time. It uses $O(|U|)$ space, as it only
stores the current set $S$ and the next candidate $u$: returning to the
parent of $S$ means removing $\max S$ and continuing with the element
after it.
\end{proof}

\subsection{Subexponential-Time Algorithm for CSP}
A Boolean \prob{Constraint Satisfaction Problem} (\prob{CSP}) instance consists
of variables $x_1,\ldots,x_N$ and constraints $(S_j,f_j)$, where
$\emptyset \subset S_j\subseteq[N]$ is the \emph{scope} and
$f_j\colon\{0,1\}^{S_j}\to\{0,1\}$ describes the constraint.
An assignment $x\in\{0,1\}^N$ satisfies the
instance if $f_j(x|_{S_j})=1$ for every $j$, where $x|_{S_j}$ denotes
the restriction of $x$ to the variables in $S_j$. The task is to
decide whether such an assignment exists. The recent refutations of the Exponential Time Hypothesis~\cite{Claude2026,OpenAI2026} extend as follows to a generalization of \prob{$k$-CNF Sat}. Details are provided in Appendix~\ref{sec:csp-proof}.

\begin{restatable}[\cite{Claude2026,OpenAI2026}]{theorem}{cspthm}
\label{thm:csp}
Let $N\geq2$, and let $I$ be a CSP instance with Boolean variables
$x_1,\ldots,x_N$ and constraints $(S_1,f_1),\ldots,(S_p,f_p)$, where
$|S_j|\leq N^{9/10}$ for every $j\in[p]$ and $\sum_{j=1}^p|S_j|=O(N)$.
Suppose that $f_j(y)$ can be computed in $N^{O(1)}$ time for every $j\in[p]$
and $y\in\{0,1\}^{S_j}$.
Then one can decide whether there exists an assignment $x\in\{0,1\}^N$ such
that $f_j(x|_{S_j})=1$ for every~$j\in[p]$.
The algorithm is deterministic and runs in $2^{O(N/\sqrt{\log N})}$ time and
$N^{O(1)}$ space.
\end{restatable}

\subsection{Matchings Connectivity Matrix}
For disjoint sets $X,Y$ with $|X|=|Y|\geq 1$, let $\perfm(X,Y)$ denote
the set of all perfect matchings between $X$ and $Y$. The bipartite
\emph{matchings connectivity matrix} $H_{X,Y}$ has rows and columns
indexed by $\perfm(X,Y)$. Its entry $H_{X,Y}[A,B]$ is $1$ if the
multigraph $A\cup B$ is a single cycle, and $0$ otherwise.
Restricting the rows and columns of the matchings connectivity matrix
on $X\cup Y$ to $\perfm(X,Y)$ gives $H_{X,Y}$, so the rank bound
of~\cite{CyganKratschNederlof2018} gives the following theorem.
\begin{theorem}\label{thm:rank}
Over $\mathbb{F}_2$, the rank of $H_{X,Y}$ is at most $2^{|X|-1}$.
\end{theorem}

\section{Sparsification with Containers}\label{sec:supports}
For a given downward-closed set family $\cS \subseteq 2^{U}$, we construct a small family $\calC$ of small subsets of $U$ such that each set $S \in \cS$ is contained in at least one member of $\calC$. We call the sets of $\calC$ \emph{containers}. The crucial assumption that we make on $\cS$ is that, for some parameters $d$ and $\ell$, it has fewer than $d^\ell$ members of size at most $\ell$, \ie $|\cS_{\leq \ell}| < d^\ell$. While we make no other assumption on~$\cS$, note that this implies that no $S \in \cS$ has cardinality $|S| \geq d\ell$.\footnote{By downward closure,
all $\binom{|S|}{\ell}\geq (|S|/\ell)^\ell\geq d^\ell$ of its $\ell$-element subsets would be in $\cS$, contradicting $|\cS_{\leq\ell}|<d^\ell$.}

We construct $\mathcal C$ as follows: We assign to each $S\in\cS$ a set $f(S)\in\cS_{<\ell}$ with $f(S)\subseteq S$, which we call its \emph{fingerprint}.
We then assign to each fingerprint $X$ a set $g(X)$ of size less than $2\ell d$ such that
$S\subseteq g(f(S))$ for every $S\in\cS$.
The family $\calC$ essentially equals $\{g(X) : X \in \cS_{<\ell}\}$, a precise definition follows later.
Thus, for each fingerprint $X$, all sets $S\in\cS$ with $f(S)=X$ are contained in the same container $g(X)\in\calC$.
Since there are at most $|\cS_{<\ell}|<d^\ell$ fingerprints, $|\mathcal C|<d^\ell$.
Formally, for each $S\in\cS$, Algorithm~\ref{alg:fg} defines its fingerprint
$f(S)$ and its container $g(f(S))$.
\begin{algorithm}[H]
  \begin{algorithmic}[1]
    \item[] \algcomment{Input $S \in \cS$}
    \STATE $F\gets\emptyset$;\quad $R\gets\emptyset$;\quad $A\gets\{u\in U:\{u\}\in\cS\}$\label{line:init}
	\WHILE{$|A|>\ell d$\label{line:stop}}
	\STATE $\deg(v)\gets\bigl|\{T\in\cS_{\le\ell}: \ F\cup\{v\}\subseteq T\subseteq U\setminus R\}\bigr|$\label{line:deg}\hfill\algcomment{Using \cref{lem:enum} on family $\cS_{\leq\ell}$}
	\STATE $v\gets$ the first element (in the fixed order on $U$) of $A$ with minimum $\deg(v)$\label{line:choose}
	\LineIfElse{$v\in S$}{$F\gets F\cup\{v\}$}{$R\gets R\cup\{v\}$}\label{line:move}
	\STATE $A\gets\{u\in U\setminus(F\cup R):F\cup\{u\}\in\cS\}$\label{line:cand}
	\ENDWHILE
	\STATE $f(S) \gets F$\label{line:f}
	\STATE $g(f(S)) \gets F\cup A$\label{line:g}
  \end{algorithmic}
  \caption{Constructing the fingerprint $f(S)$ and the member $g(f(S))$
  of $\mathcal C$ that covers $S$.}
  \label{alg:fg}
\end{algorithm}

This procedure maintains two disjoint sets $F$ and $R$, both initially empty.
The set $F$ consists of the elements
accepted into the fingerprint, and $R$ consists of the rejected elements.
The set $A$ consists of the \emph{active} elements, namely those
$v\in U\setminus(F\cup R)$ for which $F\cup\{v\}\in\cS$.
At each step, if $|A|>\ell d$, the algorithm chooses an active element $v$
that occurs in the fewest sets $T\in\cS_{\leq\ell}$ that are consistent
with all decisions made so far, breaking ties by a fixed order on~$U$.
If~$v\in S$, the algorithm accepts $v$ and adds it to $F$.
Otherwise, it rejects $v$ and adds it to~$R$.
Once~$|A|\leq\ell d$, the algorithm returns $F$ as the fingerprint
$f(S)$ and $F\cup A$ as the member $g(f(S))$ that covers~$S$.

The key observation, which we will prove below, is that the algorithm behaves identically on inputs
$S$ and $f(S)$. In particular, any two inputs with the same fingerprint
yield the same member of $\mathcal C$, so $g$ is well-defined.
We also prove that $|F|<\ell$, which together with $|A|\leq\ell d$ at termination
gives $|g(f(S))|<2\ell d$.

\begin{lemma}[Container lemma]\label{lem:sparsification}
Let $\cS\subseteq 2^U$ be downward-closed, let $\ell$ be a positive
integer, and let $d\geq 1$ satisfy $|\cS_{\leq\ell}|<d^\ell$.
Given a membership oracle for $\cS_{\leq\ell}$, we can enumerate
$q<d^\ell$ sets $C_1,\ldots,C_q\subseteq U$ with the following guarantee.
The family $\mathcal C=\{C_1,\ldots,C_q\}$ satisfies $|C|<2\ell d$ for every
$C\in\mathcal C$, and every $S\in\cS$ is contained in some $C\in\mathcal C$.
If each membership oracle call takes at most $\tau$ time and uses at most $\sigma$ working space,
the enumeration takes $\tau d^{2\ell}|U|^{O(1)}$ total time and uses
$\sigma+|U|^{O(1)}$ working space.
\end{lemma}

\begin{proof}
Fix $S\in\cS$ and consider the run of Algorithm~\ref{alg:fg} on input $S$.
We first show that
$S\subseteq F\cup A$ at termination. Take any $u\in S\setminus F$.
Since Line~\ref{line:move} rejects only elements outside $S$, we have
$u\notin R$. Moreover, $F\cup\{u\}\subseteq S$, so $F\cup\{u\}\in\cS$
by downward closure. Thus $u\in A$ by the definition of~$A$,
and hence $S\subseteq F\cup A=g(f(S))$.

Now compare the runs on $S$ and $f(S)$. The only line that reads the
input $S$ is Line~\ref{line:move}. For each element $v$ tested in the run
on $S$, we have $v\in S$ if and only if $v\in f(S)$: the elements
accepted at this line are precisely those that form the final fingerprint.
Thus replacing $S$ by $f(S)$ leaves every decision unchanged. Both runs
return the same fingerprint, so $f(f(S))=f(S)$, and the same set $F\cup A$.
In particular, any two inputs with fingerprint $X$ return the same container
as the run on $X$, so $g(X)$ is well-defined.

For the rest of the proof, we need the following claim:
\begin{claim}\label{clm:con}
Throughout the algorithm, $|F|$ is smaller than $\ell$.
\end{claim}
\begin{proof}
Call a set $T\in\cS$ a \emph{candidate} if $|T|\leq\ell$ and
$F\subseteq T\subseteq U\setminus R$, and let $x$ be the number of candidates.
Initially, $x=|\cS_{\leq\ell}|<d^\ell$.
By Line~\ref{line:deg}, $\deg(u)$ counts the candidates containing $u$.
Each candidate has at most $\ell$ elements, so
$\sum_{u\in A}\deg(u)\leq\ell x$. The element $v$ chosen in
Line~\ref{line:choose} has minimum degree, so its degree is at most
the average. Thus $\deg(v)\leq\ell x/|A|<x/d$, where the last
inequality uses $|A|>\ell d$.

If $v$ is accepted, the remaining candidates are exactly those containing $v$,
so the new value of $x$ is exactly $\deg(v)$. Rejecting $v$ cannot
increase $x$. Hence $x<d^{\ell-|F|}$ throughout the algorithm.
If $|F|$ ever reached $\ell$, this bound would give $x<1$.
Yet $F$ itself would be a candidate, since it is disjoint from $R$ and
$F\subseteq S$ implies $F\in\cS$ by downward closure, which is a
contradiction.
\end{proof}

Let $\mathcal C=\{g(f(X)):X\in\cS_{<\ell}\}$. To compute $\mathcal C$,
we enumerate $\cS_{<\ell}$ using \cref{lem:enum} and output
$g(f(X))$ for each $X$ by running Algorithm~\ref{alg:fg} on $X$.
We claim that every $S\in\cS$ is contained in some $C\in\mathcal C$. Indeed, for every
$S\in\cS$, its fingerprint $f(S)$ belongs to $\cS_{<\ell}$ by downward
closure and \cref{clm:con}. Since the runs on $S$ and $f(S)$ have
the same output, $g(f(S))\in\mathcal C$. Together with~$S\subseteq g(f(S))$,
this shows that $S$ is contained in a member of $\mathcal C$.

Thus the number of outputs is at most $|\cS_{<\ell}|<d^\ell$.
At termination, $|F|<\ell$ and $|A|\leq\ell d$, so every member
$F\cup A$ of $\mathcal C$ has size less than $2\ell d$.

Each run has at most $|U|$ iterations. In each iteration, we compute
all degrees by a single enumeration of $\cS_{\leq\ell}$ using
\cref{lem:enum}. Since $|\cS_{\leq\ell}|<d^\ell$, this takes
$\tau d^\ell|U|^{O(1)}$ time and $\sigma+|U|^{O(1)}$ space. Updating $A$ uses
at most $|U|$ additional queries, each on a set $F\cup\{u\}$ of size
at most $\ell$ by \cref{clm:con}. With fewer than $d^\ell$ runs,
the total time is $\tau d^{2\ell}|U|^{O(1)}$, and the space is $\sigma+|U|^{O(1)}$.
\end{proof}

\section{\texorpdfstring{$k$}{k}-Set Cover in Subexponential Time}\label{sec:set-cover}\label{sec:cover-canonical}
Fix an integer $n$. For a set family $\calF\subseteq 2^{[n]}$, a
\emph{cover} is a subfamily of $\calF$ whose union is $[n]$.
Let $\scov(\calF)$ be the minimum size of a cover, with
$\scov(\calF)=\infty$ if no cover exists. Recall that in the $k$-\textsc{Set Cover} problem,
each set in $\calF$ has size at most $k$, and the task is to compute
$\scov(\calF)$.

In Section~\ref{subsec:sparse}, we apply the container lemma (Lemma~\ref{lem:sparsification})
to obtain a subexponential number of $k$-\textsc{Set Cover} instances on
the same universe. Each instance contains at most $n(\log n)^{O(k)}$ of
the original sets, and at least one of these
instances retains a minimum cover. In Section~\ref{subsec:sparsesc}, we reduce each sparse
instance to CSP instances and apply the algorithm of Theorem~\ref{thm:csp}.

\subsection{Sparsification for Set Cover}\label{subsec:sparse}
Our approach is to apply the container lemma
(Lemma~\ref{lem:sparsification}) to a downward-closed family
$\cS\subseteq 2^{\calF}$ that contains at least one 
of the minimum covers of $[n]$. To construct such a family $\cS$, we group
the subfamilies of $\calF$ by their union $X\subseteq[n]$. In each group,
we call the lexicographically first subfamily of minimum size the
\emph{canonical cover} $K(X)$. We take $\cS$ to be the family of all
such~$K(X)$. Then $\cS$ contains at least one minimum cover of~$[n]$, namely
$K([n])$.

Each canonical cover is determined by its union, and the union of at most
$\ell$ input sets has at most $k\ell$ elements. Hence
$|\cS_{\leq\ell}|\leq\sum_{s=0}^{k\ell}\binom{n}{s}$, independently
of $|\calF|$. Below we show that $\cS$ is downward-closed and choose
$d$ and $\ell$ so that $\sum_{s=0}^{k\ell}\binom{n}{s}<d^\ell$.
The container lemma (Lemma~\ref{lem:sparsification}) then gives the
desired sparsification bounds.

Our algorithm will use
$\ell=\lfloor n/\sqrt{\log n}\rfloor$ and
$d=(6n/(k\ell))^k=(O(\sqrt{\log n}/k))^k$.
With this value of $\ell$, we generate at most
$d^\ell=(\log n)^{O(kn/\sqrt{\log n})}$ sub-instances, each with at most
$2d\ell=n(\log n)^{O(k)}$ sets, in $(\log n)^{O(kn/\sqrt{\log n})}$ time.

\begin{lemma}\label{lem:cover-sparsification}
There is an algorithm that, given integers $k,\ell,n$ satisfying $\ell \leq n/(2k)$, and a set family $\calF \subseteq \binom{[n]}{\leq k}$ of $m$ sets, lists set families $\calF_1,\ldots,\calF_q \subseteq \calF$ with
\begin{enumerate}[label=\textup{(\roman*)}]
\item $\scov(\calF)=\min_{i \in [q]}\scov(\calF_i)$,
\item $q \leq d^{\ell}$,
\item $|\calF_i| \leq 2d\ell$ for each $i \in [q]$,
\end{enumerate}
where $d:=\left(\frac{6n}{k\ell}\right)^k$.
The algorithm uses $2^{k\ell}d^{2\ell}(n + m)^{O(1)}$ time and polynomial space. 
\end{lemma}
\begin{proof}
Let $\calF = \{F_1,\ldots,F_m\}$.
We first define the family $\cS\subseteq 2^{[m]}$ to which we apply
Lemma~\ref{lem:sparsification}:

\paragraph{Canonical covers.}
Define a total order $\prec$ on subsets of $[m]$: Say $S \prec S'$ if either $|S| < |S'|$, or $|S|=|S'|$ and $S$ is lexicographically before $S'$ (\ie $\min(S\mathbin{\triangle} S') \in S$).
Equivalently, $S\prec S'$ if and only if $w(S)<w(S')$, where
$w(S):=\sum_{i\in S}(2^m-2^{m-i})$.
Indeed, $w(S)=|S|2^m-\sum_{i\in S}2^{m-i}$ with
$0\leq\sum_{i\in S}2^{m-i}<2^m$, so smaller sets have smaller weight.
If $|S|=|S'|$, the set containing $i=\min(S\mathbin{\triangle} S')$ has the smaller
weight, since $2^{m-i}>\sum_{j>i}2^{m-j}$.
In particular,
distinct subsets of $[m]$ have distinct weights.

For every set $X\subseteq [n]$ that is the union of a subfamily of $\calF$,
the \emph{canonical cover} $K(X)$ is the smallest element of $\{S \subseteq [m] : \bigcup_{i \in S} F_i=X \}$ with respect to $\prec$. Define
\[
\cS := \{ K(X) : X \subseteq [n] \text{ is the union of a subfamily of } \calF \}.
\]
We now verify the two conditions of the container lemma
(Lemma~\ref{lem:sparsification}): $\cS$ is downward-closed
(\cref{clm:scdc}), and $|\cS_{\leq\ell}|<d^\ell$
(\cref{clm:scsize}).
The membership oracle that the lemma requires is given in the running-time
analysis (\cref{clm:member}).

\begin{claim}\label{clm:scdc}
The family $\cS$ is downward-closed.
\end{claim}
\begin{proof}
Let $S=K(X)$, $T\subseteq S$, and $Y=\bigcup_{i\in T}F_i$.
We show that $T=K(Y)$.
Let $T'=K(Y)$ and~$S'=T'\cup(S\setminus T)$.
Then $\bigcup_{i\in S'}F_i=Y\cup\bigcup_{i\in S\setminus T}F_i=X$, so
$w(S)\leq w(S')$ by the choice of $S$.
As every element has positive weight and $w(T')\leq w(T)$ by the choice of
$T'$,
\[
  w(S)\leq w(S')\leq w(T')+w(S\setminus T)\leq w(T)+w(S\setminus T)=w(S).
\]
Hence $w(T')=w(T)$, and thus $T'=T$ since distinct sets have distinct
weights.
\end{proof}

\begin{claim}\label{clm:scsize}
$|\cS_{\leq\ell}|<d^\ell$.
\end{claim}
\begin{proof}
A canonical cover is determined by its
union, and the union of at most $\ell$ sets has at most $k\ell$ elements since each of them is of size at most $k$. Hence 
\begin{equation}\label{eq:scdeg}
|\cS_{\leq \ell }| \leq 
\sum_{s=0}^{k \ell} \binom{n}{s} \leq (k\ell+1) \left(\frac{ne}{k \ell}\right)^{k \ell} \le 2^{k\ell} \left(\frac{ne}{k\ell}\right)^{k\ell}
  = \left(\frac{2ne}{k\ell}\right)^{k\ell}
  < \left(\frac{6n}{k\ell}\right)^{k\ell}
  = d^{\ell},
\end{equation}
where we use that $k\ell \leq n/2$ and the standard inequality $\binom{n}{s}\leq \left(\frac{ne}{s}\right)^s$ in the second step.
\end{proof}

\paragraph{The sub-instances.}
By \cref{clm:scdc,clm:scsize}, we can apply Lemma~\ref{lem:sparsification} with $U=[m]$ and the family $\cS \subseteq 2^{[m]}$.
For each set $C_i$ listed by the lemma, output $\calF_i=\{F_j:j\in C_i\}$.
If a cover exists, some $C_i$ contains the canonical minimum cover $K([n])$.
Since each $\calF_i$ is a subfamily of $\calF$, this proves~(i), including when no cover exists.
The bounds on the number and size of the sets $C_i$ give~(ii) and~(iii).

\paragraph{Running time.}
Lemma~\ref{lem:sparsification} needs a membership oracle for
$\cS_{\leq\ell}$, which the following claim provides.
\begin{claim}\label{clm:member}
Given $S\subseteq[m]$, we can decide whether $S\in\cS$ in
$2^{k|S|}(n+m)^{O(1)}$ time and polynomial space.
\end{claim}
\begin{proof}
Let $X=\bigcup_{j\in S}F_j$. We have $S\in\cS$ if and only if $S=K(X)$,
so it suffices to rule out both of the following possibilities.
\begin{enumerate}[label=\textup{(\arabic*)}]
\item There is an $S'\subseteq[m]$ with $|S'|<|S|$ and $\bigcup_{j\in S'}F_j=X$.
\item There is an index $i\in[m]\setminus S$ such that some $S'\subseteq[m]$
with $|S'|=|S|$ and $\bigcup_{j\in S'}F_j=X$ satisfies
$S'\cap[i-1]=S\cap[i-1]$ and $i\in S'$.
\end{enumerate}

Consider the following decision problem. Given $W\subseteq X$, $J\subseteq[m]$,
and a nonnegative integer~$r$, decide whether there exists a set $T\subseteq J$
with $|T|=r$ and $W\subseteq\bigcup_{j\in T}F_j$.

By inclusion--exclusion, the number of such sets $T$ is
\[
  \sum_{Z\subseteq W}(-1)^{|Z|}
  \binom{|\{j\in J:F_j\cap Z=\varnothing\}|}{r}.
\]
Indeed, a choice of $r$ indices leaving exactly $U\subseteq W$ uncovered
contributes $\sum_{Z\subseteq U}(-1)^{|Z|}$, which is $1$ if $U=\varnothing$
and $0$ otherwise. We test whether the count is positive by summing one term
at a time, using $2^{|W|}(n+m)^{O(1)}$ time and polynomial space.

For (1), we take $W=X$ and $J=\{j\in[m]:F_j\subseteq X\}$ and try each
$0\leq r<|S|$. For (2), we try each $i\in[m]\setminus S$ with $F_i\subseteq X$.
Since $S'\cap[i]=(S\cap[i-1])\cup\{i\}$, we still need to choose
$r=|S|-|S\cap[i-1]|-1$ indices larger than $i$. If $r<0$, we skip $i$.
Otherwise, we query the decision problem with this $r$,
$J=\{j\in[m]:j>i,\ F_j\subseteq X\}$, and
$W=X\setminus\bigl(F_i\cup\bigcup_{j\in S\cap[i-1]}F_j\bigr)$.

We make $O(m)$ queries, each with $|W|\leq |X|\leq k|S|$, giving the claimed bounds.
\end{proof}
Hence each oracle query takes $2^{k\ell}(n+m)^{O(1)}$ time and polynomial
space, and Lemma~\ref{lem:sparsification} gives a total running time of
$2^{k\ell}d^{2\ell}(n+m)^{O(1)}$ and polynomial space.
\end{proof}
\subsection{Solving Sparse Set Cover}\label{subsec:sparsesc}
We now solve the sparse instances listed by Lemma~\ref{lem:cover-sparsification}, which have only $n(\log n)^{O(k)}$ sets.
We encode a cover by assigning each element to an input set containing it, which needs only $O(n\log(km/n))$ bits, and apply Theorem~\ref{thm:csp}.
Splitting the elements and the sets into groups and encoding the assignment block by block keeps every constraint small, as required by Theorem~\ref{thm:csp}.

\begin{lemma}\label{lem:cover-count}
There is an algorithm that, given a set family
$\calF\subseteq\binom{[n]}{\leq k}$ of $m$ sets with $m \leq n^{1.1}$ and $k \le \log n$,  computes $\scov(\calF)$ in
$(1+km/n)^{O(n/\sqrt{\log n})}$ time and polynomial space.
\end{lemma}
\begin{proof}
Let $\calF=\{F_1,\ldots,F_m\}$, and let $G$ be the bipartite graph on $[m]$ and $[n]$, with an edge $(i,u)$ whenever $u\in F_i$.
Call $M\subseteq E(G)$ a \emph{semi-matching} if every $u\in[n]$ lies in exactly one edge of $M$. Let $V(M)$ be the set of endpoints of $M$.
For every semi-matching $M$, the sets $F_i$ with $i\in V(M)\cap[m]$ form a cover, and $\scov(\calF)$ is the minimum of $|V(M)\cap[m]|$ over all semi-matchings~$M$.

\paragraph{Encoding a semi-matching with CSP variables.} Partition $[m]$ and $[n]$ into
$z=\lceil n^{1/4}\rceil$ parts $I_1,\ldots,I_z$ and $U_1,\ldots,U_z$ of
size at most $\lceil m/z\rceil$ and $\lceil n/z\rceil$, respectively.
Let $E_{p,q}$ be the set of edges of $G$ between $I_p$ and $U_q$, and for a semi-matching $M$, let $M_{p,q}=M\cap E_{p,q}$.

We guess $r_{p,q}=|M_{p,q}|$ and the number $r_p$ of sets in $I_p$ used by $M$. Formally, enumerate all tuples $(r_p,r_{p,q})_{p,q}$ satisfying 
$r_{p,q},r_p\in\{0,\ldots,n\}$, $r_{p,q}\leq|E_{p,q}|$ and
$\sum_p r_{p,q}=|U_q|$ for every $q$. There are at most
$(n+1)^{z^2+z}=2^{O(\sqrt n\log n)}$ such tuples, and hence it suffices to decide for each tuple whether there is some semi-matching $M$ with $|M_{p,q}|=r_{p,q}$ and $|V(M)\cap I_p|=r_p$ for all
$p,q$. Then $\scov(\calF)$ is the minimum of $\sum_p r_p$ over the tuples
for which this holds.
To decide this, we use a CSP instance with a block $X_{p,q}$ of
$\lceil\log\binom{|E_{p,q}|}{r_{p,q}}\rceil$ variables that encodes the chosen $r_{p,q}$-sized subset $\eta(X_{p,q})=M_{p,q}$ of $E_{p,q}$ for all $p,q$ for a fixed polynomial-time decodable encoding $\eta$.

\paragraph{Constraints.} For every $q \in [z]$, add a constraint $C_q$ on variables in $X_{1,q},\ldots,X_{z,q}$ requiring that each $u\in U_q$ lies in exactly one edge of
$M_{1,q}\cup\cdots\cup M_{z,q}$. For every $p \in [z]$, add a constraint $C'_p$ on
variables in $X_{p,1},\ldots,X_{p,z}$ requiring that exactly $r_p$ vertices of $I_p$ lie in edges of
$M_{p,1}\cup\cdots\cup M_{p,z}$ (\ie $|V(M)\cap I_p|=r_p$).

\paragraph{Correctness.} This follows immediately since the constraints check directly for a semi-matching.

\paragraph{Running time and space.}
The number of variables $N$ of the produced CSP instances is
\[
\begin{aligned}
    N = \sum_{p,q} |X_{p,q}| &= \sum_{p,q} \left\lceil\log\binom{|E_{p,q}|}{r_{p,q}}\right\rceil\\
    &\leq z^2 + \sum_{p,q} \log\binom{|E_{p,q}|}{r_{p,q}}
    \leq z^2+\log\binom{km}{n} = O(n\log(km/n)),
\end{aligned}
\]
where we use that $\sum_{p,q}r_{p,q}=|M|=n$, $\sum_{p,q}|E_{p,q}|\leq km$ and that $\log\binom{a_1}{b_1}+\log\binom{a_2}{b_2}\leq \log \binom{a_1+a_2}{b_1+b_2}$ in the second inequality.

For each $p$, the constraint $C'_p$ is on variables in $X_{p,q}$ and there are at most $\sum_{q}|X_{p,q}| \leq \sum_{q}|E_{p,q}|\leq k|I_p|\leq k\lceil m/z\rceil \leq n^{9/10}\leq N^{9/10}$ of them, for large enough $n$.
Analogously, $C_q$ is on variables in $X_{p,q}$ and $\sum_p |X_{p,q}| \le z+\sum_p r_{p,q}\log km =z+|U_q|\log km\leq n^{9/10}\leq N^{9/10}$.

Each variable in $X_{p,q}$ is used only by $C_q$ and $C'_p$, and hence occurs in at most $2$ constraints.
Hence the algorithm of Theorem~\ref{thm:csp} runs in $(n+m)^{O(1)}$ space and time
\[
2^{O(N/\sqrt{\log N})}=2^{O\left(n\log(km/n) / \sqrt{\log O(n\log(km/n))}\right)} = (1+km/n)^{O(n / \sqrt{\log n})}.
\]
\end{proof}

\subsection{The proof of Theorem~\ref{thm:set-cover}}
Let $\ell=\lfloor n/\sqrt{\log n}\rfloor$ and $d=(6n/(k\ell))^k$.
As $k=\epsilon\sqrt{\log n}$ with $\epsilon\leq1/3$, we have $k\ell\leq\epsilon n$; in particular,
$\ell\leq n/(2k)$. Moreover, $n/\ell\leq2\sqrt{\log n}$, so $d\leq(12/\epsilon)^k$.

\paragraph{Sparsification.}
Lemma~\ref{lem:cover-sparsification} lists families
$\calF_1,\ldots,\calF_q\subseteq\calF$ with
$\scov(\calF)=\min_{i\in[q]}\scov(\calF_i)$, $q\leq d^\ell$, and
$|\calF_i|\leq2\ell d$. As $d^\ell\leq(12/\epsilon)^{k\ell}\leq(12/\epsilon)^{\epsilon n}$, this takes
$2^{k\ell}d^{2\ell}(n+m)^{O(1)}=2^{O(\epsilon\log(1/\epsilon)\,n)}(n+m)^{O(1)}$
time and polynomial space, and $q\leq2^{O(\epsilon\log(1/\epsilon)\,n)}$.

\paragraph{Solving the sparse instances.}
As each $\calF_i$ is listed, we compute $\scov(\calF_i)$ and keep the minimum.
Since $k|\calF_i|/n\leq2dk\ell/n\leq d\leq(12/\epsilon)^k$, which
is $n^{o(1)}$ as $\epsilon\leq1/3$, Lemma~\ref{lem:cover-count} computes
each $\scov(\calF_i)$ in $(12/\epsilon)^{O(kn/\sqrt{\log n})}=2^{O(\epsilon\log(1/\epsilon)\,n)}$ time and
polynomial space, using $k=\epsilon\sqrt{\log n}$.
Over all $q$ families, this takes $q\cdot2^{O(\epsilon\log(1/\epsilon)\,n)}=2^{O(\epsilon\log(1/\epsilon)\,n)}$ time, and processing one family at a time uses polynomial space.
Together with the sparsification, this takes $2^{O(\epsilon\log(1/\epsilon)\,n)}(n+m)^{O(1)}$ time.

\section{Hamiltonicity in Subexponential Time}\label{sec:hamiltonicity}\label{sec:completion-minima}\label{sec:ham-supports}
In this section, we give a subexponential-time algorithm for
\textsc{Hamiltonicity}. In Section~5.1, we use the container lemma
(Lemma~\ref{lem:sparsification}) to sparsify the edge set of the input
graph. In particular, we list a subexponential number of subgraphs on
the same vertex set, each with $O(n\log^2 n)$ edges. If the input graph
has a Hamiltonian cycle, at least one of these subgraphs has one.
In Section~\ref{sec:ham-count}, we reduce each sparse instance to CSP
instances and apply Theorem~\ref{thm:csp}.

\subsection{Sparsification for Hamiltonicity}
Let $G=(V,E)$ be a directed graph on $n$ vertices.
We sparsify the edge set $E$ by applying the container lemma
(Lemma~\ref{lem:sparsification}) with ground set $U=E$, using each
output $C_i\subseteq E$ to construct sparse \textsc{Hamiltonicity}
instances on $V$. For technical
simplicity, we work with Hamiltonian paths rather than Hamiltonian
cycles. We aim to ensure that, for every ordered pair of vertices $(x,y)$, if $G$
has an \emph{$x$-$y$ Hamiltonian path}, that is, a directed path from
$x$ to $y$ that visits every vertex exactly once, then some $(V,C_i)$
contains an $x$-$y$ Hamiltonian path. Then $G$ has a Hamiltonian cycle
if and only if $(V,C_i\cup\{(y,x)\})$ has a Hamiltonian cycle for some
$i$ and some edge $(y,x)\in E$.

To apply the container lemma, we need a downward-closed family
$\cS\subseteq 2^E$ that contains an $x$-$y$ Hamiltonian path for every
ordered pair $(x,y)$ for which one exists, yet has few small members. As in Section~\ref{subsec:sparse}, we choose a canonical representative
for each such pair $(x,y)$, namely the lexicographically first
$x$-$y$ Hamiltonian path, and include its edge set in $\cS$.
To make $\cS$ downward-closed, we need to include every subset of the
edge set of each chosen Hamiltonian path, and such a subset may consist
of several vertex-disjoint paths.

To define $\cS$ formally, we first introduce some terminology.
A \emph{linkage} is a set $S \subseteq E$ of edges that forms vertex-disjoint directed
paths, each with at least two vertices.
If $X$, $I$ and $Y$ are the sets of first, internal, and last vertices of
these paths, then we call $S$ an \emph{$(X,Y)$-linkage through~$I$}.
Following the paths of $S$ defines a matching
\[
    M_{S} := \{ \{x,y\} : x\in X,\ y\in Y,\  S \text{ contains a path from $x$ to $y$}\}.
\]
We say that $S$ is \emph{compatible} with a perfect matching
$M\in\perfm(X,Y)$ if $M_S\cup M$ is a single cycle.
Here $M_S\cup M$ is a multigraph, so for $|X|=1$ the two copies of the same
pair form a cycle.
Equivalently, the undirected multigraph $S\cup M$ is a single cycle, as
replacing each path by a single edge joining its endpoints turns it into $M_S\cup M$.

For each choice of $X,I,Y$ and $M\in\perfm(X,Y)$, we include in $\cS$
the lexicographically first $(X,Y)$-linkage through $I$ compatible
with $M$, if one exists.
In particular, when $X=\{x\}$,~$Y=\{y\}$, and $I=V\setminus\{x,y\}$,
the eligible linkages are exactly the $x$-$y$ Hamiltonian paths in $G$.
Thus, if $G$ has an $x$-$y$ Hamiltonian path, $\cS$ contains an
$x$-$y$ Hamiltonian path in $G$.

Below, we show that $\cS$ satisfies the hypotheses of the container
lemma (Lemma~\ref{lem:sparsification}), which then yields the sets
$C_i\subseteq E$ with the desired property.

\begin{lemma}\label{lem:ham-sparsification}
There is an algorithm that, given $G=(V,E)$, lists edge sets $E_1,\ldots,E_q \subseteq E$ with
\begin{enumerate}[label=\textup{(\roman*)}]
\item $G$ has a Hamiltonian cycle if and only if $(V,E_i)$ has a
Hamiltonian cycle for some $i\in[q]$,
\item $q\leq 2^{O(n\log\log n/\log^2 n)}$,
\item $|E_i|=O(n\log^2 n)$ for each $i\in[q]$.
\end{enumerate}
It runs in $2^{O(n/\log n)}$ time and uses polynomial space.
\end{lemma}
\begin{proof}
We first define the family $\cS\subseteq 2^{E}$ on which we apply
Lemma~\ref{lem:sparsification}:

\paragraph{Canonical linkages.} For disjoint $X,I,Y\subseteq V$ with $|X|=|Y|>0$ and
$M\in\perfm(X,Y)$, let
\[
  \calL(X,I,Y,M):=\{S\subseteq E: S \text{ is an $(X,Y)$-linkage through $I$
  that is compatible with $M$}\}.
\]
If $\calL(X,I,Y,M)\neq\emptyset$, let $K(X,I,Y,M)$ be its
lexicographically first member. Equivalently, writing the edges in order
as $e_1,\ldots,e_m$ and setting $w(e_i)=2^m-2^{m-i}$ and $w(S):=\sum_{e\in S}w(e)$, we define $K(X,I,Y,M)$
to be the unique member of minimum weight.
Define
\[
  \cS:=\{\emptyset\}\cup\{K(X,I,Y,M):\calL(X,I,Y,M)\neq\emptyset\}.
\]
Set $\ell:=\lceil n/\log^2 n\rceil$ and $d:=4(en/\ell)^2$.
We now verify the two conditions of the container lemma
(Lemma~\ref{lem:sparsification}): $\cS$ is downward-closed
(\cref{clm:HCdc}), and $|\cS_{\leq\ell}|<d^\ell$
(\cref{clm:ham-size}).
The membership oracle that the lemma requires is given in the running-time
analysis (\cref{clm:ham-member}).

\begin{claim}\label{clm:HCdc}
The family $\cS$ is downward-closed.
\end{claim}
\begin{proof}
Let $S=K(X,I,Y,M)$, let $\emptyset\neq T\subseteq S$, and let $X_T$, $I_T$,
and $Y_T$ be the first, internal, and last vertices of $T$.
Orient the edges of $M$ from $Y$ to $X$. Removing $T$ from the
resulting directed cycle leaves a collection $R$ of paths from $Y_T$
to $X_T$. Let $M_R\in\perfm(X_T,Y_T)$ be the matching that pairs the two
endpoints of each path of $R$.

Contracting each path of $R$ to an edge turns the cycle $S\cup M=T\cup R$
into $T\cup M_R$, so $T\in\calL(X_T,I_T,Y_T,M_R)$.
Let $T'=K(X_T,I_T,Y_T,M_R)$ and $S'=(S\setminus T)\cup T'$.
As $T'$ has the same in- and out-degrees as $T$ and $T'$ is disjoint from $S\setminus T$, the set $S'$ has the same
in- and out-degrees as $S$.
Moreover, contracting the paths of $R$ turns $S'\cup M=T'\cup R$ into the
cycle $T'\cup M_R$, so $S'\in\calL(X,I,Y,M)$.
By the choice of $S$ and $T'$,
\[
  w(S)\leq w(S')\leq w(T')+w(S\setminus T)\leq w(T)+w(S\setminus T)=w(S).
\]
Hence $w(T')=w(T)$, and thus $T=T'\in\cS$ since distinct sets have distinct
weights.
Since $\emptyset\in\cS$ as well, $\cS$ is downward-closed.
\end{proof}

\begin{claim}\label{clm:ham-size}
$|\cS_{\leq\ell}|<d^\ell$.
\end{claim}
\begin{proof}
We first show that, for every $j$, the family $\cS$ has at most
$\binom{n}{j}^2 2^j$ members of size $j$.
For $j=0$ the bound holds directly.
A member of $\cS$ of size $j>0$ equals $K(X,I,Y,M)$ for some pairwise
disjoint $X$, $I$, and $Y$ with $|X|=|Y|$ and $|X|+|I|=j$.
Such a triple is determined by the $j$-element sets $X\cup I$ and $I\cup Y$,
so there are at most $\binom{n}{j}^2$ such triples.
It remains to show that, for a fixed triple $(X,I,Y)$, the linkages
$K(X,I,Y,M)$ over all $M$ are at most $2^j$ distinct sets.

Consider the matrix whose rows are indexed by the $(X,Y)$-linkages $S$
through $I$ and whose columns are indexed by the matchings
$M\in\perfm(X,Y)$, with entry $1$ if $S$ is compatible with $M$ and $0$
otherwise.
This entry equals $H_{X,Y}[M_S,M]$, where $H_{X,Y}$ is the matchings
connectivity matrix defined in Section~2. Thus, up to repeated rows,
the matrix is a submatrix of $H_{X,Y}$.
By Theorem~\ref{thm:rank}, its rank over $\FF_2$ is at most
\[
    \rank_{\FF_2}(H_{X,Y})
    \leq 2^{|X|-1}
    \leq 2^j.
\]
List the distinct linkages $K(X,I,Y,M)$ as $S_1,\ldots,S_t$ in increasing
order of weight.
For each $i$, let $M_i$ be a matching such that $K(X,I,Y,M_i)=S_i$.
The submatrix with rows $S_1,\ldots,S_t$ and columns $M_1,\ldots,M_t$ has ones
on the diagonal and zeros above it, since for $i<i'$ the cheaper linkage
$S_i$ cannot be compatible with $M_{i'}$.
Its rank is therefore $t$, so $t\leq 2^j$.

For large enough $n$, we have $\ell\leq n/2$, and hence
$\binom{n}{j}\leq\binom{n}{\ell}\leq(en/\ell)^\ell$ for every $j\leq\ell$.
Therefore,
\[
    |\cS_{\leq\ell}|
    \leq \sum_{j=0}^{\ell}2^j\binom{n}{j}^2
    \leq (2^{\ell+1}-1)\binom{n}{\ell}^2
    < 4^\ell\left(\frac{en}{\ell}\right)^{2\ell}
    = d^\ell.
\]
\end{proof}

\paragraph{The sub-instances.}
By \cref{clm:HCdc,clm:ham-size}, we can apply
Lemma~\ref{lem:sparsification} with $U=E$ and the family $\cS\subseteq 2^E$.
It lists a family $\mathcal C$ of containers.
For every container $C\in\mathcal C$ and every edge $(x,y)\in E$, we output
the edge set $C\cup\{(x,y)\}$.
These are the sets $E_1,\ldots,E_q$, so~${q\leq|E|\cdot|\mathcal C|}$.
Suppose that $G$ has a Hamiltonian cycle, let $H$ be one of minimum weight,
and let $(x,y)\in H$.
Then $H_{y,x}:=H\setminus\{(x,y)\}$ is a $(\{y\},\{x\})$-linkage through
$V\setminus\{x,y\}$ that is compatible with $M=\{\{x,y\}\}$.
Every such linkage is a Hamiltonian path from $y$ to $x$ and closes to a
Hamiltonian cycle with $(x,y)$, so a cheaper one would contradict the choice
of $H$.
Hence $H_{y,x}=K(\{y\},V\setminus\{x,y\},\{x\},M)\in\cS$.
Some $C\in\mathcal C$ contains $H_{y,x}$, and then $C\cup\{(x,y)\}$
contains $H$.
Since each $E_i$ is a subset of $E$, this proves~(i), including when no
Hamiltonian cycle exists.
As $|E|\leq n^2$ and $|\mathcal C|<d^\ell$, we have
$q<n^2d^\ell=2^{O(n\log\log n/\log^2 n)}$, which gives~(ii).
Each $E_i$ has at most $2\ell d+1=O(n\log^2 n)$ edges, which gives~(iii).

\paragraph{Running time.}
Lemma~\ref{lem:sparsification} needs a membership oracle for
$\cS_{\leq\ell}$. The following claim provides this since $S \in \cS_{\leq\ell}$ if and only if $S \in \cS$ and $|S|\leq \ell$.
\begin{claim}\label{clm:ham-member}
One can decide whether $S\in\cS$ in $n^{O(|S|)}$ time times a polynomial in
the input size, using polynomial space.
\end{claim}
\begin{proof}
Accept $S=\emptyset$.
Otherwise, check that every vertex has in-degree and out-degree at most $1$
in $S$ and that $S$ contains no cycle, and reject $S$ if either check fails.
If $S$ passes these checks, then it is an $(X,Y)$-linkage through $I$ for a
unique triple $(X,I,Y)$.
Hence $S\in\cS$ if and only if there is a matching $M\in\perfm(X,Y)$
compatible with $S$ such that no $S'\in\calL(X,I,Y,M)$
satisfies~$w(S')<w(S)$.
Every member of $\calL(X,I,Y,M)$ has $|X|+|I|=|S|$ edges.
We therefore go through the at most $(2|X|)^{|X|}$ matchings $M$ compatible
with $S$, and for each of them through the at most
$\binom{|E|}{|S|}\leq n^{2|S|}$ sets $S'\subseteq E$ of $|S|$ edges, checking
whether $S'\in\calL(X,I,Y,M)$ and~$w(S')<w(S)$.
Enumerating them one at a time gives the bounds.
\end{proof}
Hence each oracle query takes $n^{O(\ell)}$ time times a polynomial in the
input size, and polynomial space.
As $|E|\leq n^2$ and $d^{2\ell}\leq n^{O(\ell)}$,
Lemma~\ref{lem:sparsification} gives a total running time of
$n^{O(\ell)}=2^{O(n/\log n)}$ and polynomial space.
Outputting $C\cup\{(x,y)\}$ for every edge $(x,y)\in E$ as each container $C$
is listed adds only a factor of $|E|\leq n^2$.
\end{proof}

\paragraph{Remark.}
The sparsification in Lemma~\ref{lem:ham-sparsification} also applies
to the weighted version of \textsc{Hamiltonicity}, namely the
\textsc{Traveling Salesperson Problem}. Given integer edge costs $c$,
we replace~(i) by $\minhc(E,c)=\min_{i\in[q]}\minhc(E_i,c)$, where
$\minhc(F,c)$ is the minimum cost of a Hamiltonian cycle in $(V,F)$,
or $\infty$ if none exists.
The proof is the same except that we set
$w(e_i)=2^m c(e_i)-2^{m-i}$, so minimizing weight minimizes total
cost and breaks ties lexicographically.

\subsection{Solving Sparse Hamiltonicity}\label{sec:ham-count}
We now show a reduction from \prob{Hamiltonicity} to CSP in order to apply Theorem~\ref{thm:csp}.
We stress that Lemma~\ref{lem:ham-sparse} already appeared in recent literature \cite{Tulsyan2026Hamiltonian,WuWang2026Feedback}. We include a proof for completeness, focusing on a reduction from \prob{Hamiltonicity} to the decision version of CSP, whereas the previous results reduce \prob{Hamiltonicity} to the \emph{counting} version of CSP. The advantage of our reduction to the decision version of CSP is that it may be considered to be more natural, and that such a reduction also efficiently extends to weighted extensions of \prob{Hamiltonicity.}
\begin{lemma}\label{lem:ham-sparse}
There is an algorithm that determines whether a given $n$-vertex directed graph with $O(n\log^2 n)$ edges has a Hamiltonian cycle using polynomial space and time $2^{O(n(\log\log n)^2/\sqrt{\log n})}$.
\end{lemma}
\begin{proof}
We can assume without loss of generality that $n=2^d+1$ for some integer $d$: If not, replace a vertex with a directed path, attaching its incoming edges at the first vertex and its outgoing edges at the last. This preserves Hamiltonicity and at most doubles the vertex count. Let $\Delta=\lceil(\log n)^4\rceil$.
Since the graph has $O(n\log^2 n)$ edges, only $O(n/\log^2 n)$ vertices
have outdegree greater than $\Delta$. At each of them, try every choice
of one outgoing edge and delete the others. The number of combinations of choices is $n^{O(n/\log^2 n)}=2^{O(n/\log n)}$ and hence negligible. Thus we can assume our input graph $G$ has maximum outdegree $\Delta$. In order to apply Theorem~\ref{thm:csp} we define a CSP as follows:

\paragraph{Encoding a tour with CSP variables.}
Fix a starting vertex $v_0$ and write a tour as $v_0,\ldots,v_n$ with
$v_n=v_0$.
We define a hierarchy $\mathcal{T}_0,\ldots,\mathcal{T}_{d-1}$ of triples in
$\{0,\ldots,2^{d}\}^3$ that we will use to describe the tour.
Define $\mathcal{T}_0:=\{(0,2^{d-1},2^d)\}$ and, for $\ell \in [d-1]$, define
\[
 \mathcal{T}_\ell
 :=\bigcup_{(i,j,k)\in\mathcal{T}_{\ell-1}}
   \left\{\left(i,\frac{i+j}{2},j\right),
          \left(j,\frac{j+k}{2},k\right)\right\}.
\]
For $0\leq\ell<d$, let
\[
 Z_\ell:=\bigl\{(v_i,v_j,v_k):(i,j,k)\in\mathcal{T}_\ell\bigr\}.
\]
Our goal is to encode these sets with CSP variables.
Partition $V(G)$ into $z=O(n^{1/3})$ groups $Q_1,\ldots,Q_z$ of size
at most $n^{2/3}$.
We encode each $Z_\ell$ in parts, one for each pair of groups, so that each
constraint only needs to read the parts that concern one group.
For $p,q\in[z]$, let
\[
 Z_{\ell,p,q}:=Z_\ell\cap\bigl(V(G)\times Q_p\times Q_q\bigr).
\]
Let $r_{\ell,p,q}:=|Z_{\ell,p,q}|$.
We guess these numbers.
At each level the midpoints and ends are all distinct, so for each
$\ell \in [d-1]$
\begin{equation}\label{eq:sizcons}
 \sum_{p,q}r_{\ell,p,q}=|\mathcal{T}_\ell|=2^\ell,\qquad
 \sum_{\substack{p,q\\h\in\{p,q\}}}r_{\ell,p,q}\le |Q_h|
 \quad(\text{for each }h\in[z]).
\end{equation}
Enumerate all tuples $(r_{\ell,p,q})_{\ell,p,q}$
satisfying~\eqref{eq:sizcons}, $\sum_{p,q}r_{0,p,q}=1$, and
$r_{\ell,p,q}\ge 0$.
Encoding $Z_{\ell,p,q}$ as an arbitrary subset of $V(G)\times Q_p\times Q_q$
would need too many variables.
To shorten the encoding, we restrict it to a smaller set $D_{\ell,p,q}$ of
candidate triples.
Let $\dist$ denote directed shortest-path distance.
For $0 \leq\ell <d$, let
\[
 D_{\ell,p,q}
 :=
 \begin{cases}
 \bigl\{(u,v,w)\in V(G)\times Q_p\times Q_q:
      0< \dist(u,v),\dist(v,w) \leq 2^{d-\ell-1}\bigr\},
   & \text{if $\ell >0$}\\
  \{(v_0,v,w) \in V(G) \times Q_p\times Q_q: (w,v_0) \in E(G)\},
   & \text{otherwise}.
\end{cases}
\]
We have that $Z_{\ell,p,q} \subseteq D_{\ell,p,q}$.
At level $d-1$ each distance must be one, so $(u,v),(v,w) \in E(G)$.
For each enumerated tuple with $r_{\ell,p,q}\le |D_{\ell,p,q}|$ for all
$\ell,p,q$, create a CSP instance with a block $X_{\ell,p,q}$
of $\lceil\log\binom{|D_{\ell,p,q}|}{r_{\ell,p,q}}\rceil$ binary variables
that encodes the chosen $r_{\ell,p,q}$-sized subset $\eta(X_{\ell,p,q})$
of~$D_{\ell,p,q}$, for a fixed polynomial-time decodable encoding $\eta$.
Note that this aims at encoding the tour by setting
$\eta(X_{\ell,p,q}) = Z_{\ell,p,q}$.

\paragraph{Constraints.}
The CSP has exactly two constraints for each group $Q_h$, called $C_h$ and
$C'_h$.
Let $Y^{\mathrm{mid}}_{\ell,h}$ and $Y^{\mathrm{last}}_{\ell,h}$ be all
selected triples of level $\ell$ whose middle and last vertex, respectively,
lies in~$Q_h$:
\[
 Y^{\mathrm{mid}}_{\ell,h}:=\bigcup_{q\in[z]}\eta(X_{\ell,h,q}),
 \qquad
 Y^{\mathrm{last}}_{\ell,h}:=\bigcup_{p\in[z]}\eta(X_{\ell,p,h}).
\]
Define $C_h$ to be true if for every $1\le\ell<d$, $b\in V(G)$, and
$a\in Q_h$ it holds that
\begin{equation}\label{eq:consist}
  \bigl(\exists v\; (b,v,a)\in Y^{\mathrm{last}}_{\ell,h}\bigr)
  \rightarrow
  \bigl(\exists w\;
    [(b,a,w)\in Y^{\mathrm{mid}}_{\ell-1,h}
     \lor (w,b,a)\in Y^{\mathrm{last}}_{\ell-1,h}]\bigr).
\end{equation}
Intuitively, a triple $(b,v,a)$ of level $\ell$ describes a subpath from $b$
to $a$ through $v$.
This subpath must be one of the two halves of a triple one level above.
That is, the pair $(b,a)$ must appear in a triple of level $\ell-1$, either as
its first and middle vertex, as in $(b,a,w)$, or as its middle and last
vertex, as in $(w,b,a)$.
Define $C'_h$ to be true if for every $a\in Q_h$ it holds that
\begin{equation}\label{eq:indegree}
\bigl|\{(u,v,w)\in Y^{\mathrm{mid}}_{d-1,h}:v=a\}\bigr|
+\bigl|\{(u,v,w)\in Y^{\mathrm{last}}_{d-1,h}:w=a\}\bigr|=
\begin{cases}
0, \text{ if } a=v_0,\\
1, \text{ otherwise}.
\end{cases}
\end{equation}
In other words, in triples at level $d-1$ each vertex other than $v_0$ occurs
exactly once as a middle or last vertex.
They never arrive at $v_0$, since the closing edge $(v_{n-1},v_0)$ is
separately checked by restricting $D_{0,p,q}$.

\paragraph{Correctness.}
A Hamiltonian tour satisfies~\eqref{eq:consist} and~\eqref{eq:indegree} by taking
$\eta(X_{\ell,p,q})=Z_{\ell,p,q}$. Every interval at level $\ell>0$
is one of the two halves of its parent. At the bottom level the edges
are precisely those of the path $v_0,\ldots,v_{n-1}$, so their heads
are $v_1,\ldots,v_{n-1}$, each occurring once.

Conversely, fix a satisfying assignment. For a triple $(u,v,w)$,
call $(u,w)$ its endpoint pair. Its left and right halves have endpoint
pairs $(u,v)$ and $(v,w)$, respectively. We show that each half of a
parent triple can be matched to a unique child with the same endpoint
pair.

At level $d-1$, the last vertices of the selected triples are pairwise
distinct by~\eqref{eq:indegree}. Suppose this holds at level $\ell>0$.
Then the $2^\ell$ triples at that level have distinct endpoint pairs.
By~\eqref{eq:consist}, each of these pairs occurs among the endpoint
pairs of the halves at level $\ell-1$. There are exactly
$2\cdot 2^{\ell-1}=2^\ell$ such halves, so each pair occurs exactly
once. Matching equal endpoint pairs therefore gives a bijection
between the children and the parent halves. In particular, the last
vertex of each parent is the last vertex of its right child. Since
these children have distinct last vertices, so do the parents.
Induction from the bottom level proves the claim at every level.

Now expand the unique root triple recursively, taking the left child
before the right child. At each triple $(u,v,w)$, the two subpaths
join at $v$. The bijections use every child exactly once, so the
bottom-level edges form a directed walk starting at $v_0$.
By~\eqref{eq:indegree}, this walk arrives at every other vertex exactly
once and never returns to $v_0$. It is therefore a Hamiltonian path.
If $w$ is its last vertex, the root domain guarantees that
$(w,v_0)\in E(G)$, which closes the tour.

\paragraph{Number of variables.}
Let $N$ be the number of binary variables in the constructed CSP instance.
We show that $N=O(n(\log\log n)^2)$.
Let $d_\ell:=\sum_{p,q}|D_{\ell,p,q}|$.
Note that for any $\ell>0$ we have that
\[
\begin{aligned}
    \sum_{p,q} |X_{\ell,p,q}|
    &= \sum_{p,q}
       \left\lceil\log\binom{|D_{\ell,p,q}|}{r_{\ell,p,q}}\right\rceil\\
    &\leq \sum_{p,q} \log\binom{|D_{\ell,p,q}|}{r_{\ell,p,q}}
       + |\{(p,q): r_{\ell,p,q} > 0\}|
    \leq \log\binom{d_\ell}{2^\ell} +2^\ell,
\end{aligned}
\]
where we use in the last inequality that $\sum_{p,q}r_{\ell,p,q}=2^\ell$ and
that $\log\binom{a_1}{b_1}+\log\binom{a_2}{b_2}
\leq \log \binom{a_1+a_2}{b_1+b_2}$.
Note that
\[
d_\ell \leq\min\left\{n^3,\ n(\Delta+1)^{(n-1)/2^{\ell}}\right\},
\]
since each triple in $D_{\ell,p,q}$ is determined by a path with at most
$(n-1)/2^{\ell}$ edges that starts at a vertex $v$, and $\Delta$ is the
maximum degree of the graph.
Using the standard inequality
$\binom{a}{b} \leq \left(\frac{ae}{b}\right)^b$, we obtain that
\[
\begin{aligned}
N \leq \sum_{\ell,p,q} |X_{\ell,p,q}|
&\leq \sum_{\ell} \left(2^\ell+\log\binom{d_\ell}{2^\ell}\right)\\
&\leq 2n+\sum_{\ell} 2^\ell \log(d_\ell\cdot  e/2^\ell)
= O\left(\sum_{\ell}
    \min\{2^\ell\log n,n\log(\Delta+1)\}\right).
\end{aligned}
\]
Hence, for $\theta = \log(n / \log n)=\log(n)-\log\log n$ we have
\[
N \leq \left(\sum_{\ell =0}^{\lfloor \theta \rfloor} 2^{\ell}4 \log n\right)
+\left(\sum_{\ell = \lfloor \theta \rfloor+1}^{d-1} n \log \Delta\right)
= O(n)+ O(n(\log \log n)^2).
\]

\paragraph{Arity and density.}
Since $|D_{\ell,p,q}|\leq n^3$, it follows that
$|X_{\ell,p,q}| \leq (3\log n+1)r_{\ell,p,q}$.
At level $\ell>0$, the constraint $C_h$ reads the blocks
$X_{\ell,p,q}$ with $h\in\{p,q\}$.
These are the blocks whose triples have their midpoint or last vertex in
$Q_h$.
Each such block encodes exactly $r_{\ell,p,q}$ triples, so the total number
of triples encoded by these blocks is
\[
  \sum_{\substack{p,q\in[z]\\ h\in\{p,q\}}} r_{\ell,p,q}
  \leq |Q_h|
\]
by~\eqref{eq:sizcons}.
At level zero at most one triple is selected.
Thus $C_h$ is a constraint on at most
\[
  O\bigl((1+d|Q_h|)\log n\bigr)
  = O(n^{2/3}\log^2 n)
  \leq N^{9/10}
\]
variables, for sufficiently large $n$.
The constraint $C'_h$ reads only the blocks $X_{d-1,p,q}$ with
$h\in\{p,q\}$, so the same bound holds for it.
Each binary variable in $X_{\ell,p,q}$ occurs in at most four constraints:
$C_p$, $C_q$, $C'_p$ and $C'_q$.
Hence, we can apply Theorem~\ref{thm:csp}.

\paragraph{Running time and space.}
The sets $D_{\ell,p,q}$ can be computed with any polynomial time directed
shortest paths algorithm.
Each truth-table entry can be computed in $n^{O(1)}$ time.
There are at most $(n+1)^{dz^2}=2^{O(n^{2/3}\log^2 n)}$ possibilities for the
tuples $(r_{\ell,p,q})_{\ell,p,q}$, which is within the time budget and
subsumed by the following term.
Processing them sequentially uses polynomial space and takes total time
\[
 2^{O(N/\sqrt{\log N})}
 = 2^{O\left(n (\log \log n)^2  / \sqrt{\log(n (\log \log n)^2)}\right)}
 = 2^{O\left(n (\log \log n)^2 / \sqrt{\log n}\right)}.
\]
\end{proof}

\subsection{The proof of Theorem~\ref{thm:hamiltonicity}}
Apply
Lemma~\ref{lem:ham-sparsification} to enumerate edge sets
$E_1,\ldots,E_q\subseteq E$ such that $G$ has a Hamiltonian cycle if and only if $(V,E_i)$ has a Hamiltonian cycle for some $i \in [q]$.

For each $E_i$, apply Lemma~\ref{lem:ham-sparse} to
$(V,E_i)$. Accept if any call returns yes, and reject otherwise. Both algorithms are deterministic, and processing
one edge set at a time uses polynomial space.

The sparsification takes $2^{O(n/\log n)}n^{O(1)}$ time and produces
at most $q=2^{O(n\log\log n/\log^2 n)}$ sets, each of $O(n\log^2 n)$ edges. Thus the total running time is
\[
  2^{O(n/\log n)}n^{O(1)}
  + q\,2^{O(n(\log\log n)^2/\sqrt{\log n})}
  = 2^{O(n(\log\log n)^2/\sqrt{\log n})}.
\]
\section*{Acknowledgements}
TK and JN thank Andreas Bj\"orklund and Petteri Kaski for many stimulating discussions on topics related to this manuscript. In particular, Andreas shared a proof of a result similar to Lemma~\ref{lem:ham-sparse} with us shortly after the publication of~\cite{Claude2026,OpenAI2026}.

TK was supported in part by JST CREST Grant Number JPMJCR24Q2, Japan, and JST ERATO Grant Number JPMJER2301, Japan. JN was supported by the project COALESCE (“Combinatorially and Algebraically Decomposing Search Spaces”) that has received funding from the European Research Council (ERC), grant agreement No 101171685.

\section*{Declaration of generative AI use}
In light of concurrent overlapping works~\cite{chen2026refutingsetcoverconjecture,saurabh}. We provide more information of how our results were obtained.
ChatGPT 6 Astra generated the main new ideas of applying the container method on November 2. Since then, the authors simplified the proof considerably (removing, among others, unnecessary recursion), found context such as its relation to the sparsification lemma of~\cite{ImpagliazzoPaturiZane2001} and~\cite{CyganEtAl2016}, and worked on an improved exposition. In all of these tasks we were assisted by ChatGPT and Claude.

\bibliography{ref}
\appendix
\section{Proof of Theorem~\ref{thm:csp}}\label{sec:csp-proof}
\cspthm*
A \emph{Boolean tensor network} is a bipartite graph $H$ with a
Boolean function $T_v$ at each vertex~$v$, taking one bit for each
incident edge. Its \emph{contraction} is
\[
  Z=\sum_{x\in\{0,1\}^{E(H)}}\prod_{v\in V(H)}T_v(x|_{E_v}),
\]
where $E_v$ is the set of edges incident with $v$ and
$x|_{E_v}$ restricts the edge assignment $x$ to those edges.
We use the following special case of
\citet[Theorem~D.1, $\ell=1$]{OpenAI2026}.

\begin{theorem}[Boolean tensor contraction]\label{thm:bool-contraction}
Fix a constant $C\geq 1$ and integers $s\geq 2$ and $1\leq P\leq Cs$.
Let a Boolean tensor network have at most $Cs$ vertices, at most
$Cs$ edges, and maximum degree at most $\lceil s^{9/10}\rceil$.
Let $D$ be the total bit length of the graph and the vertex-function
descriptions. If a fixed deterministic procedure evaluates any
vertex function on given incident bits in $(s+D)^{O(1)}$ time,
then $Z\bmod 2^P$ can be computed deterministically in
$2^{O(s/\sqrt{\log s})}(s+D)^{O(1)}$ time and $(s+D)^{O(1)}$ space.
\end{theorem}

\begin{proof}[Proof of Theorem~\ref{thm:csp}]
Define $H$ as follows:
For each $j \in [p]$ create a vertex $c_j$.
For each $j\in [p]$ and occurrence of a variable $v_i \in S_j$, create a vertex $b_{ij}$, and add edges $\{b_{ij},c_j\}$.

Connect the occurrence $\{b_{ij} : j \in [p]\}$ associated with one variable $v_i$ in a path, subdividing each path edge to maintain bipartiteness. For every vertex $v$ that is either an occurrence vertex or obtained from subdividing a path edge, the function $T_v$ outputs $1$ if all its incident bits in $x$ agree.
For all $j \in [p]$, we set $T_{c_j}(x|_{E_{c_j}})$ to be equal to $f_j(x|_{S_j})$.
The graph is bipartite, with the occurrence vertices on one side and the
constraint and subdivision vertices on the other.

The equality conditions force all edges for each variable to
carry the same bit. Thus the edge assignments contributing one
to $Z$ are in bijection with the satisfying assignments on the
occurring variables. Since $0\leq Z\leq 2^N$, the
instance is hence satisfiable if and only if $Z>0$.

There are at most $3\sum_j |S_j|=O(N)$ edges and $O(N)$
vertices. The maximum degree is at most $\max\{3,N^{9/10}\}$.
Copy the description of each $f_j$ to its constraint vertex.
Since $p\leq\sum_j|S_j|=O(N)$ and each $f_j$ can be evaluated in $N^{O(1)}$
time, the total description length is~$D=N^{O(1)}$, and each vertex function
is evaluable in $N^{O(1)}$ time.

Apply Theorem~\ref{thm:bool-contraction} with $s=2N$ and
$P=N+1$. Since $Z<2^{N+1}$, the returned residue is zero exactly
when the instance is unsatisfiable. The running time is
$2^{O(N/\sqrt{\log N})}$ and the space is $N^{O(1)}$.
\end{proof}
\end{document}